\documentclass[]{article}

\usepackage[margin=0.75in]{geometry}
\usepackage[capposition=top]{floatrow}
\usepackage{xcolor}
\usepackage{amsmath}
\usepackage{amsfonts}
\usepackage{graphicx}
\usepackage{float}
\usepackage{hyperref}
\usepackage{setspace}
\usepackage{multicol}
\usepackage{lipsum}
\usepackage{algorithm}
\usepackage{algpseudocode}
\usepackage{pythonhighlight}

\title{On the importance of imputation model congeniality when addressing exposure misclassification}
\author{Chenwei Fang\textsuperscript{1}, Jessie K Edwards\textsuperscript{2}, Paul N Zivich\textsuperscript{2}}
\date{%
	\textsuperscript{1}Department of Biostatistics, Gillings School of Global Public Health, University of North Carolina at Chapel Hill, Chapel Hill, NC\\%
	\textsuperscript{2}Department of Epidemiology, Gillings School of Global Public Health, University of North Carolina at Chapel Hill, Chapel Hill, NC\\%
	~\\
	\today
}

\begin{document}
	
\maketitle

\begin{abstract}
	Inverse probability weighting (IPW) is commonly used to address confounding in observational studies. A key assumption is that the exposure is measured without error. Exposure misclassification can distort the estimated propensity scores and effect estimate. Recasting measurement error as a missing data problem motivates the use of multiple imputation to correct for misclassification. Like multiple imputation for missing data, multiple imputation for measurement error relies on congenial models, i.e., restrictions encoded in the imputation and analysis models are aligned. To highlight the importance of congeniality when using imputation to address measurement error, we review the congeniality assumption. We demonstrate the issues that can result from uncongenial models in measurement error settings with IPW using Monte Carlo simulation experiments. These simulations illustrate the importance of imputation model specification.
\end{abstract}

\section*{Introduction}

Measurement error poses a fundamental challenge to epidemiologic research \cite{edwardsAllYourData2015}, as mismeasurement can produce bias even after applying methods to address confounding (e.g., inverse probability weighting [IPW]) \cite{shuCausalInferenceMeasurement2019, nabQuantitativeBiasAnalysis2020, woodImpactNondifferentialExposure2018}. To address measurement error, one can use validation data. When these additional data are available, a variety of approaches have been developed to address measurement error and allow for estimation of causal parameters \cite{coleMultipleimputationMeasurementerrorCorrection2006, edwardsMultipleImputationAccount2015, richardsonBespokeInstrumentalVariable2022, edwardsFlexiblyAccountingExposure2020, edwardsAccountingMisclassifiedOutcomes2013, vansmedenReflectionModernMethods2020}, like the Average Causal Effect (ACE). One approach is to treat measurement error as a missing data problem \cite{edwardsAllYourData2015}, which motivates the use of imputation methods. Multiple Imputation for Measurement Error (MIME) models the positive and negative predictive values directly, so it assumes the predictive values are transportable between the validation and study data \cite{coleMultipleimputationMeasurementerrorCorrection2006, edwardsMultipleImputationAccount2015, edwardsFlexiblyAccountingExposure2020}. Reparameterized Imputation for Measurement Error (RIME) instead assumes that sensitivity and specificity are transportable. Thus, even with validation data, accounting for measurement error relies on modeling assumptions \cite{foxCommonMisconceptionsValidation2020, rossLeveragingExternalValidation2024, edwardsWhenDoesDifferential2023}. 

When using imputation to correct for misclassification, the imputation model must be `congenial' with the analytic model \cite{mengMultipleImputationInferencesUncongenial1994a}. Congeniality is a well-recognized assumption when using imputation to address missing data \cite{mengMultipleImputationInferencesUncongenial1994a, bartlettBootstrapInferenceMultiple2020, liInvitedCommentaryMixing2024}, but may be less acknowledged when applying imputation for measurement error. To clarify the role of congeniality, we review this modeling assumption in the context of estimating the ACE with exposure misclassification. Using Monte Carlo simulation experiments, we illustrate the bias that can result when using an uncongenial model for exposure misclassification with RIME.

\section*{Illustrative Example}

To define the ACE, we rely on the potential outcome framework \cite{splawa-neymanApplicationProbabilityTheory1990}. The population ACE is denoted by $\psi = E[Y(1) - Y(0)]$, where $Y(x)$ is the potential outcome under exposure $x$ and $E[\cdot]$ is the expected value function. To estimate $\psi$, suppose we have $n$ independent and identically distributed observations consisting of $(Z_i^*, X_i^*, Y_i^*)$, where $Y_i^*$ is the measured outcome, $X_i^*$ is the measured exposure, and $Z_i^*$ is the measurements of a sufficient set of confounding variables. Hereafter, we suppose that the outcome and confounding variables are measured without error (i.e., $Y_i^* = Y_i$ and $Z_i^* = Z_i$). 

When there is no exposure measurement error, $X_i^* = X_i$, the ACE can be identified under the assumptions of causal consistency and conditional exchangeability with positivity by $Z_i$ \cite{hernanEstimatingCausalEffects2006}. An estimator for the ACE is the Hajek IPW estimator, 
\begin{equation}
	\hat{\psi} = \frac{\sum_{i=1}^{n} Y_i X_i w(X_i, Z_i; \eta)}{\sum_{i=1}^{n} X_i w(X_i, Z_i; \eta)} - \frac{\sum_{i=1}^{n} Y_i (1 - X_i) w(X_i, Z_i; \eta)}{\sum_{i=1}^{n} (1 - X_i) w(X_i, Z_i; \eta)}
	\label{HajekIPW}
\end{equation}
where $w(X_i, Z_i; \eta) = \frac{X_i}{\pi_X(Z_i; \eta)} + \frac{1-X_i}{1-\pi_X(Z_i; \eta)}$ is the inverse probability of treatment weight and $\pi_X(Z_i;\eta)$ is a statistical model for the propensity score.

When there is exposure measurement error (i.e., $X_i^* \ne X_i$) and $X_i^*$ is used in place of $X_i$, Equation \eqref{HajekIPW} can be biased. The misassignment of some exposures to the wrong category impacts both the estimation of the propensity scores and the weighted mean. Let $\alpha = \Pr(X_i^* = 1 \mid X_i = 1)$ denote sensitivity and $\beta = \Pr(X_i = 0 \mid X_i = 0)$ denote specificity of $X_i^*$ for $X_i$. For didactic purposes, suppose both values are known to us (which is often not the case in practice, but the following implications also apply when using validation data), that exposure measurement error is non-differential by $Y$ and $Z$, and that these values are marginally transportable to the population our data represents. As RIME assumes sensitivity and specificity are transportable, we use that method.

RIME estimates the predictive values using the study data and $(\alpha, \beta)$ \cite{edwardsFlexiblyAccountingExposure2020, lylesSensitivityAnalysisMisclassification2010}. To apply RIME, we need to estimate $\Pr(X_i = 1 \mid Y_i, Z_i)$. For example, we might consider estimation via a logistic model, such as $\mu_X(Y_i, Z_i; \gamma) = \text{expit}(\gamma_0 + \gamma_1 Y_i + \gamma_2 Z_i)$. However, that model cannot be directly estimated since $X_i$ is unmeasured in our data. Instead, following from non-differential exposure misclassification, 
\begin{equation*}
	\Pr(X_i^* = 1 \mid Y_i, Z_i) = \alpha \Pr(X_i = 1 \mid Y_i, Z_i) + (1 - \beta) \Pr(X_i = 0 \mid Y_i, Z_i)
\end{equation*}
which for $\alpha + \beta \ne 1$ can be rewritten as 
\begin{equation*}
	\Pr(X_i = 1 \mid Y_i,Z_i) = \frac{\Pr(X_i^* = 1 \mid Y_i, Z_i) - (1-\beta)}{\alpha + \beta - 1}.
\end{equation*}
Therefore, we can now estimate $\mu_X(Y_i,Z_i; \gamma)$ for a known $(\alpha, \beta)$. The coefficients in this measurement error model, $\gamma$, can then be estimated through the likelihood provided in Edwards et al. \cite{edwardsFlexiblyAccountingExposure2020} As detailed in Appendix 1, those coefficients can then be used to impute value of $X_i$. Multiple imputation can be computationally intensive, so an alternative is fractional imputation \cite{kimParametricFractionalImputation2011}. With this approach, two copies of each row in the data are created. The first copy has $X_i$ set to one and is weighted by $\gamma_i = \Pr(X_i = 1 \mid X_i^*,Y_i,Z_i)$. The second copy has $X_i$ set to zero and is weighted by $1 - \gamma_i$. These predicted values are then used in subsequent analysis steps. In our motivating example, the duplicated records are used to fit a weighted logistic regression model for the propensity score, $\pi_X(Z_i; \gamma)$. The ACE is then estimated in the duplicated data, where $X_i w(X_i,Z_i;\eta)$ is replaced with $\gamma_i w(1,Z_i;\eta)$ and $(1-X_i) w(X_i,Z_i;\eta)$ is replaced with $(1-\gamma_i) w(0,Z_i;\eta)$ in Equation \eqref{HajekIPW}.

Given that measurement error is non-differential, one might be tempted to simplify the imputation model, $\mu_X(Y_i, Z_i; \gamma)$. For example, one might consider dropping $Z_i$ for a potential precision gain, to alleviate data sparsity concerns, or for convenience. However, this model for measurement error would no longer be `congenial' with the analysis model. Congeniality is the notion that the imputation model does not place any additional restrictions on the relationships between variables beyond those made in the analysis model \cite{mengMultipleImputationInferencesUncongenial1994a}. In Equation \eqref{HajekIPW}, $X_i$ is related to $Z_i$ through the propensity score $\pi_X(Z_i; \eta)$ and to $Y_i$ through the (possible) causal effect. For the imputation model to be congenial with \eqref{HajekIPW}, it must include $(Z_i, Y_i)$. 

For intuition, consider the removal of $Z_i$ from $\mu_X(Y_i,Z_i;\gamma)$. With that imputation model, the imputed values of $X_i$ will not be directly associated with the observed values of $Z_i$, i.e., the association is null except through $Y_i$. As the relationship between the observed $Z_i$ and the imputed $X_i$ would be distorted, the estimated propensity score is then biased, as well as the estimated ACE. Now consider if the imputation model did not include $Y_i$. Within strata of $Z$, such a model would impute the same values of $X$ for $Y=0$ and $Y=1$ on average, inducing a null bias. To show that uncongenial models for measurement error can induce appreciable bias, we conducted a Monte Carlo simulation experiment.

\section*{Simulation}

\subsection*{Setup}

As with the motivating example, we consider estimation of the ACE with exposure misclassification. Here, $Z$ is a single covariate and exposure misclassification is nondifferential. We consider two main scenarios: a null ACE ($\psi = 0$) and a non-null ACE ($\psi = 1$). Two other aspects were varied for each scenario: $Z$ was a binary variable versus a continuous variable. In both cases, $Z$ induced approximately the same amount of confounding per standard deviation. Second, we consider cases where exposure misclassification was small ($\alpha = \beta = 0.95$) and moderate ($\alpha=0.7,\beta=0.8$). These quantities were held at their true values across all scenarios (i.e., not estimated). A total of 1000 iterations with $n=1,000$ were simulated in each scenario. As supplementary results, we also assessed $n=100$ and $n=10,000$.

For reference, we applied the Hajek IPW estimator using the true exposure value. The first competing IPW estimator used $X_i^*$ and assumed no measurement error. This estimator is expected to be unbiased for $\psi=0$ and be biased towards the null for $\psi = 1$ \cite{jurekProperInterpretationNondifferential2005}. The second and third estimators were IPW estimators that used RIME to account for exposure misclassification, with the first relying on an uncongenial imputation model (i.e., excluded $Z_i$) and the second using a congenial model.  

To assess the performance of the above approaches, we compared bias, empirical standard error, and root measure squared error \cite{morrisUsingSimulationStudies2019}. All simulations were conducted in R (v4.4.0, Vienna, AUT) with the \texttt{tidyverse}, \texttt{foreach}, and \texttt{doParallel} packages.

\subsection*{Results}

\begin{figure}[H]
	\centering
	\caption{Bias for the Estimators by Scenario, Distribution of Z, and Extent of Exposure Misclassification, $n = 1000$}
	\includegraphics[width=0.70\linewidth]{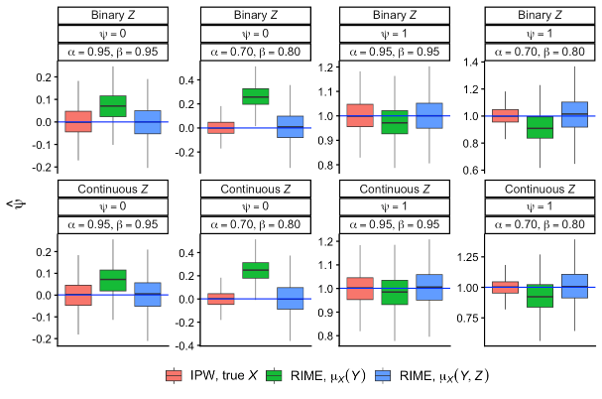} 
	\floatfoot{
		Estimated average treatment effect across 1,000 simulated data sets for the competing estimators. Boxes show the median and interquartile range, whiskers extend to 1.5 times the interquartile range. The blue horizontal line corresponds to the true ATE.
	}
	\label{Fig1}
\end{figure}

As expected, the IPW estimator using $X_i$ was unbiased (Figures \ref{Fig1}, A1, A2). When exposure misclassification was ignored, bias was present in scenarios with non-null causal effects. When using RIME with a congenial imputation model, results were approximately unbiased across all scenarios. For RIME with uncongenial models, estimates were biased in all scenarios examined, including when the ACE was null (Tables 1, A1, A2). In other words, uncongeniality induced bias that would not have been present had the IPW estimator that ignored exposure misclassification been applied. This result in particular highlights the danger of an uncongenial imputation model. 

\section*{Conclusion}

Imputation is a fundamental tool in epidemiology. As highlighted here, concerns of model congeniality extend beyond missing data to measurement error. In practical terms, when using imputation to address measurement error in the presence of confounding, the imputation for the predictive values must include the outcome and all confounding variables. Omitting these variables can result in appreciable bias, highlight the earlier warnings provided by Lyles and Lin, and Edwards et al. \cite{lylesSensitivityAnalysisMisclassification2010, edwardsFlexiblyAccountingExposure2020} While our example assumed the sensitivity and specificity are known, congeniality concerns similarly arise when sensitivity and specificity are estimated using validation data. Likewise, even though we reviewed congeniality for RIME, the same concern arises for MIME. Ensuring congeniality can be difficult in some settings (e.g., sparse data). Work on multiple imputation for missing data has considered approaches to ensure statistical inference remains valid with uncongenial models \cite{mengMultipleImputationInferencesUncongenial1994a, bartlettBootstrapInferenceMultiple2020,robinsInferenceImputationEstimators2000, gigantiMultipleImputationVarianceEstimation2020}. While not addressing bias, these techniques could plausibly be applied with MIME or RIME to retain valid statistical inference with uncongenial models.

~\\~\\~\\
\textbf{Conflicts of Interest}: None to declare. 
~\\
\textbf{Financial Support}: Research reported in this publication was supported by National Institute of Allergy and Infectious Diseases of the National Institutes of Health under award numbers K01AI177102 (PNZ) and R01Al198037 (PNZ, JKE). The content is solely the responsibility of the authors and does not necessarily represent the official views of the National Institutes of Health.
~\\
\textbf{Data and Code}: Code used for simulation experiments is publicly available on GitHub at \url{https://github.com/pzivich/publications-code}.

\small
\bibliography{references}{}

\begin{thebibliography}{10}

\bibitem{edwardsAllYourData2015}
J.~K. Edwards, S.~R. Cole, and D.~Westreich, ``All your data are always
  missing: Incorporating bias due to measurement error into the potential
  outcomes framework,'' {\em International Journal of Epidemiology}, vol.~44,
  pp.~1452--1459, Aug. 2015.

\bibitem{shuCausalInferenceMeasurement2019}
D.~Shu and G.~Y. Yi, ``Causal inference with measurement error in outcomes:
  {{Bias}} analysis and estimation methods,'' {\em Statistical Methods in
  Medical Research}, vol.~28, pp.~2049--2068, July 2019.

\bibitem{nabQuantitativeBiasAnalysis2020}
L.~Nab, R.~H.~H. Groenwold, M.~{van Smeden}, and R.~H. Keogh, ``Quantitative
  {{Bias Analysis}} for a {{Misclassified Confounder}},'' {\em Epidemiology
  (Cambridge, Mass.)}, vol.~31, pp.~796--805, Nov. 2020.

\bibitem{woodImpactNondifferentialExposure2018}
M.~Wood, S.~Chrysanthopoulou, H.~Nordeng, and K.~L. Lapane, ``The impact of
  nondifferential exposure misclassification on the performance of propensity
  scores for continuous and binary outcomes: A simulation study,'' {\em Medical
  care}, vol.~56, pp.~e46--e53, Aug. 2018.

\bibitem{coleMultipleimputationMeasurementerrorCorrection2006}
S.~R. Cole, H.~Chu, and S.~Greenland, ``Multiple-imputation for
  measurement-error correction,'' {\em International Journal of Epidemiology},
  vol.~35, no.~4, pp.~1074--1081, 2006.

\bibitem{edwardsMultipleImputationAccount2015}
J.~K. Edwards, S.~R. Cole, D.~Westreich, H.~Crane, J.~J. Eron, W.~C. Mathews,
  R.~Moore, S.~L. Boswell, C.~R. Lesko, M.~J. Mugavero, and C.~{for the},
  ``Multiple imputation to account for measurement error in marginal structural
  models,'' {\em Epidemiology (Cambridge, Mass.)}, vol.~26, no.~5,
  pp.~645--652, 2015.

\bibitem{richardsonBespokeInstrumentalVariable2022}
D.~B. Richardson, A.~P. Keil, J.~K. Edwards, S.~R. Cole, and E.~J.
  Tchetgen~Tchetgen, ``A {{Bespoke Instrumental Variable Approach}} to
  {{Correction}} for {{Exposure Measurement Error}},'' {\em American Journal of
  Epidemiology}, vol.~191, pp.~1954--1961, Oct. 2022.

\bibitem{edwardsFlexiblyAccountingExposure2020}
J.~K. Edwards, S.~R. Cole, and M.~P. Fox, ``Flexibly {{Accounting}} for
  {{Exposure Misclassification With External Validation Data}},'' {\em American
  Journal of Epidemiology}, 2020.

\bibitem{edwardsAccountingMisclassifiedOutcomes2013}
J.~K. Edwards, S.~R. Cole, M.~A. Troester, and D.~B. Richardson, ``Accounting
  for {{Misclassified Outcomes}} in {{Binary Regression Models Using Multiple
  Imputation With Internal Validation Data}},'' {\em American Journal of
  Epidemiology}, vol.~177, no.~9, pp.~904--912, 2013 received 28.

\bibitem{vansmedenReflectionModernMethods2020}
M.~{van Smeden}, T.~L. Lash, and R.~H.~H. Groenwold, ``Reflection on modern
  methods: Five myths about measurement error in epidemiological research,''
  {\em International Journal of Epidemiology}, vol.~49, pp.~338--347, Feb.
  2020.

\bibitem{foxCommonMisconceptionsValidation2020}
M.~P. Fox, T.~L. Lash, and L.~M. Bodnar, ``Common misconceptions about
  validation studies,'' {\em International Journal of Epidemiology}, vol.~49,
  pp.~1392--1396, Aug. 2020.

\bibitem{rossLeveragingExternalValidation2024}
R.~K. Ross, S.~R. Cole, J.~K. Edwards, P.~N. Zivich, D.~Westreich, J.~L.
  Daniels, J.~T. Price, and J.~S.~A. Stringer, ``Leveraging external validation
  data: The challenges of transporting measurement error parameters,'' {\em
  Epidemiology}, vol.~35, no.~2, pp.~196--207, 2024.

\bibitem{edwardsWhenDoesDifferential2023}
J.~K. Edwards, S.~R. Cole, B.~E. {Shook-Sa}, P.~N. Zivich, N.~Zhang, and C.~R.
  Lesko, ``When {{Does Differential Outcome Misclassification Matter}} for
  {{Estimating Prevalence}}?,'' {\em Epidemiology}, vol.~34, p.~192, Mar. 2023.

\bibitem{mengMultipleImputationInferencesUncongenial1994a}
X.-L. Meng, ``Multiple-{{Imputation Inferences}} with {{Uncongenial Sources}}
  of {{Input}},'' {\em Statistical Science}, vol.~9, no.~4, pp.~538--558, 1994.

\bibitem{bartlettBootstrapInferenceMultiple2020}
J.~W. Bartlett and R.~A. Hughes, ``Bootstrap inference for multiple imputation
  under uncongeniality and misspecification,'' {\em Statistical Methods in
  Medical Research}, vol.~29, pp.~3533--3546, Dec. 2020.

\bibitem{liInvitedCommentaryMixing2024}
C.~X. Li and P.~N. Zivich, ``Invited commentary: Mixing multiple imputation and
  bootstrapping for variance estimation,'' {\em American Journal of
  Epidemiology}, vol.~193, pp.~1477--1481, Oct. 2024.

\bibitem{splawa-neymanApplicationProbabilityTheory1990}
J.~{Splawa-Neyman}, D.~M. Dabrowska, and {\relax TP}.~Speed, ``On the
  application of probability theory to agricultural experiments. {{Essay}} on
  principles. {{Section}} 9,'' {\em Statistical Science}, pp.~465--472, 1990.

\bibitem{hernanEstimatingCausalEffects2006}
M.~A. Hern{\'a}n and J.~M. Robins, ``Estimating causal effects from
  epidemiological data,'' {\em Journal of Epidemiology \& Community Health},
  vol.~60, pp.~578--586, July 2006.

\bibitem{lylesSensitivityAnalysisMisclassification2010}
R.~H. Lyles and J.~Lin, ``Sensitivity analysis for misclassification in
  logistic regression via likelihood methods and predictive value weighting,''
  {\em Statistics in medicine}, vol.~29, pp.~2297--2309, Sept. 2010.

\bibitem{kimParametricFractionalImputation2011}
J.~K. Kim, ``Parametric fractional imputation for missing data analysis,'' {\em
  Biometrika}, vol.~98, no.~1, pp.~119--132, 2011.

\bibitem{jurekProperInterpretationNondifferential2005}
A.~M. Jurek, S.~Greenland, G.~Maldonado, and T.~R. Church, ``Proper
  interpretation of non-differential misclassification effects: Expectations vs
  observations,'' {\em International Journal of Epidemiology}, vol.~34,
  pp.~680--687, June 2005.

\bibitem{morrisUsingSimulationStudies2019}
T.~P. Morris, I.~R. White, and M.~J. Crowther, ``Using simulation studies to
  evaluate statistical methods,'' {\em Statistics in Medicine}, vol.~38,
  no.~11, pp.~2074--2102, 2019.

\bibitem{robinsInferenceImputationEstimators2000}
J.~M. Robins and N.~Wang, ``Inference for {{Imputation Estimators}},'' {\em
  Biometrika}, vol.~87, no.~1, pp.~113--124, 2000.

\bibitem{gigantiMultipleImputationVarianceEstimation2020}
M.~J. Giganti and B.~E. Shepherd, ``Multiple-{{Imputation Variance Estimation}}
  in {{Studies With Missing}} or {{Misclassified Inclusion Criteria}},'' {\em
  American Journal of Epidemiology}, vol.~189, pp.~1628--1632, Dec. 2020.

\end{thebibliography}
\bibliographystyle{ieeetr}

\begin{table}[H]
	\caption{Bias, Empirical Standard error, and Root Mean Squared Error of 5 estimators of the Average Treatment Effect, by scenario, Distribution of Z, and Amount of Exposure Misclassification for $n=1000$}
	\begin{tabular}{lllccc}
		\hline
		&                        &                                        & Bias   & ESE   & RMSE  \\ \cline{4-6} 
		\multicolumn{3}{l}{Scenario 1 ($\psi=0$)}                                &        &       &       \\
		& \multicolumn{2}{l}{Binary $Z$, $\alpha=\beta=0.95$}             &        &       &       \\
		&                        & IPW, true $X$                          & 0.001  & 0.067 & 0.067 \\
		&                        & IPW, $X^*$                             & 0.001  & 0.065 & 0.065 \\
		&                        & RIME, uncongenial                      & 0.072  & 0.068 & 0.099 \\
		&                        & RIME, congenial                        & 0.001  & 0.074 & 0.074 \\
		& \multicolumn{2}{l}{Binary $Z$, $\alpha=0.70$, $\beta=0.80$}     &        &       &       \\
		&                        & IPW, true $X$                          & 0.001  & 0.067 & 0.067 \\
		&                        & IPW, $X^*$                             & 0.004  & 0.063 & 0.063 \\
		&                        & RIME, uncongenial                      & 0.263  & 0.103 & 0.282 \\
		&                        & RIME, congenial                        & 0.009  & 0.139 & 0.139 \\
		& \multicolumn{2}{l}{Continuous $Z$, $\alpha=\beta=0.95$}         &        &       &       \\
		&                        & IPW, true $X$                          & 0.002  & 0.068 & 0.068 \\
		&                        & IPW, $X^*$                             & 0.001  & 0.068 & 0.068 \\
		&                        & RIME, uncongenial                      & 0.069  & 0.069 & 0.098 \\
		&                        & RIME, congenial                        & 0.004  & 0.077 & 0.077 \\
		& \multicolumn{2}{l}{Continuous $Z$, $\alpha=0.70$, $\beta=0.80$} &        &       &       \\
		&                        & IPW, true $X$                          & 0.002  & 0.068 & 0.068 \\
		&                        & IPW, $X^*$                             & 0.000  & 0.064 & 0.064 \\
		&                        & RIME, uncongenial                      & 0.247  & 0.100 & 0.266 \\
		&                        & RIME, congenial                        & 0.002  & 0.136 & 0.136 \\
		\multicolumn{3}{l}{Scenario 2 ($\psi=1$)}                                &        &       &       \\
		& \multicolumn{2}{l}{Binary $Z$, $\alpha=\beta=0.95$}             &        &       &       \\
		&                        & IPW, true $X$                          & 0.001  & 0.067 & 0.067 \\
		&                        & IPW, $X^*$                             & -0.119 & 0.068 & 0.137 \\
		&                        & RIME, uncongenial                      & -0.026 & 0.072 & 0.077 \\
		&                        & RIME, congenial                        & 0.001  & 0.076 & 0.076 \\
		& \multicolumn{2}{l}{Binary $Z$, $\alpha=0.70$, $\beta=0.80$}     &        &       &       \\
		&                        & IPW, true $X$                          & 0.001  & 0.067 & 0.067 \\
		&                        & IPW, $X^*$                             & -0.531 & 0.068 & 0.535 \\
		&                        & RIME, uncongenial                      & -0.086 & 0.123 & 0.150 \\
		&                        & RIME, congenial                        & 0.012  & 0.141 & 0.141 \\
		& \multicolumn{2}{l}{Continuous $Z$, $\alpha=\beta=0.95$}         &        &       &       \\
		&                        & IPW, true $X$                          & 0.002  & 0.068 & 0.068 \\
		&                        & IPW, $X^*$                             & -0.120 & 0.070 & 0.139 \\
		&                        & RIME, uncongenial                      & -0.017 & 0.075 & 0.077 \\
		&                        & RIME, congenial                        & 0.004  & 0.078 & 0.078 \\
		& \multicolumn{2}{l}{Continuous $Z$, $\alpha=0.70$, $\beta=0.80$} &        &       &       \\
		&                        & IPW, true $X$                          & 0.002  & 0.068 & 0.068 \\
		&                        & IPW, $X^*$                             & -0.534 & 0.068 & 0.538 \\
		&                        & RIME, uncongenial                      & -0.070 & 0.130 & 0.147 \\
		&                        & RIME, congenial                        & 0.008  & 0.141 & 0.141 \\ \hline
	\end{tabular}
	\floatfoot{
		ESE: empirical standard error, RMSE: root mean squared error, IPW: inverse probability weighting, RIME: reparametrized imputation for measurement error. \\
		Bias: the mean of the difference between the estimator and truth, ESE: standard deviation of the point estimates from each estimator, RMSE: square root of the bias squared plus the ESE squared.
	}
\end{table}

\newpage

\section*{Appendix}

\subsection*{Appendix 1: Reparameterized Imputation for Measurement Error}

Following Edwards et al., the predictive values are estimated in the study data using the known sensitivity and specificity. First, a logistic model for the probability of exposure given the outocme and the confounder is specified, e.g., 
\begin{equation*}
	\mu_X(Y_i, Z_i; \eta) = \text{expit}(\gamma_0 + \gamma_1 Y_i + \gamma_2 Z_i)
\end{equation*}
Since $X$ is unobserved, this model cannot be estimated directly with the observed data. Under nondifferential misclassification, 
\begin{equation*}
	\Pr(X_i^* = 1 \mid Y_i, Z_i) = \alpha \Pr(X_i = 1 \mid Y_i, Z_i) + (1-\beta) \Pr(X_i = 0 \mid Y_i, Z_i)
\end{equation*}
which provides a way to estimate $\mu_X(Y_i, Z_i; \eta)$ using $X_i^*$. For estimation of $\gamma$, we use maximum likelihood. The likelihood for $n$ independent and identically distributed observations is 
\begin{equation*}
	L(\gamma) = \prod_{n=1}^{n} \left\{ \alpha \mu_i + (1-\beta)(1-\mu_i) \right\}^{X_i^*} \times \left\{ (1-\alpha) \mu_i + \beta(1-\mu_i) \right\}^{1-X_i^*}
\end{equation*}
where $\mu_i = \mu_X(Y_i, Z_i; \gamma)$. The maximum likelihood estimate, $\hat{\gamma}$, is then the value of $\gamma$ that maximized $L(\gamma)$. 

After $\gamma$ is estimated, the analysis model can be applied. Here, the data is then organized for fractional imputation. Each record is duplicated, with one copy assigned $X=1$ and weighted by $\lambda_i$ and the other assigned $X=0$ and weighted by $1-\lambda_i$, where 
\begin{equation*}
	\lambda_i =
	\begin{cases}
		\frac{\alpha \mu_X(Y_i,Z_i;\gamma)}{\alpha \mu_X(Y_i,Z_i;\gamma) + (1-\beta)[1-\mu_X(Y_i,Z_i;\gamma)]} & X_i^* = 1 \\
		\frac{(1-\alpha) \mu_X(Y_i,Z_i;\gamma)}{(1-\alpha) \mu_X(Y_i,Z_i;\gamma) + \beta[1-\mu_X(Y_i,Z_i;\gamma)]} & X_i^* = 0
	\end{cases}
\end{equation*}
Using these duplicated records, a weighted logistic regression model is used to estimate the propensity score, e.g., $$\pi_X(Z_i; \eta, \gamma) = \text{expit}(\eta_0 + \eta_1 Z_i), $$
using the assigned values of $X$ and the predictive value weights. The estimated propensity scores can then be used to construct inverse probability of treatment weights,
\begin{equation*}
	w(X_i, Z_i; \eta, \lambda) = \frac{X_i}{\pi_X(Z_i; \eta, \gamma)} + \frac{1-X_i}{1-\pi_X(Z_i; \eta, \gamma)}
\end{equation*}
which can then be multiplied with the predictive value weight to create the overall weight for each observation. Finally, the Hajek IPW estimator can be applied by using the duplicated data to fit a model for $Y$ conditional on the exposure, e.g., $E[Y \mid X] = \beta_0 + \beta_1 X$ weighted by the previous overall weight for each observation.

\subsection*{Appendix 2: Data Generating Mechanism}

Here, $Z_i$ was generated as $Z_i \sim \text{Bernoulli}(0.4)$ for the binary case and $Z_i \sim \text{Normal}(0, 1)$ for the continuous case. The remainder of variables were generated as:
\begin{equation*}
	X_i \sim \text{Bernoulli}(\text{expit}(\kappa(Z_i - \bar{Z}_i)))
\end{equation*}
\begin{equation*}
	Y_i \sim  \delta_1 X_i + \delta_2 Z_i + \text{Normal}(0,1)
\end{equation*}
\begin{equation*}
	X_i^* \sim \text{Bernoulli}(\alpha X_i + (1-\beta)(1-X_i))
\end{equation*}
In the binary case, $\kappa = \log(4)$ and $\delta_2 = 2$. For the continuous case, $\kappa = \log(2)$ and $\delta_2 = 1$. For scenario 1, $\delta_1 = 0$. For scenario 2, $\delta_1 = 1$.

\subsection*{Appendix 3: Additional Simulation Results}

\setcounter{table}{0}                   
\renewcommand\thetable{A\arabic{table}}
\setcounter{figure}{0}
\renewcommand{\thefigure}{A\arabic{figure}}

\begin{figure}[H]
	\centering
	\caption{Bias for the Estimators by Scenario, Distribution of Z, and Extent of Exposure Misclassification, $n = 100$}
	\includegraphics[width=0.70\linewidth]{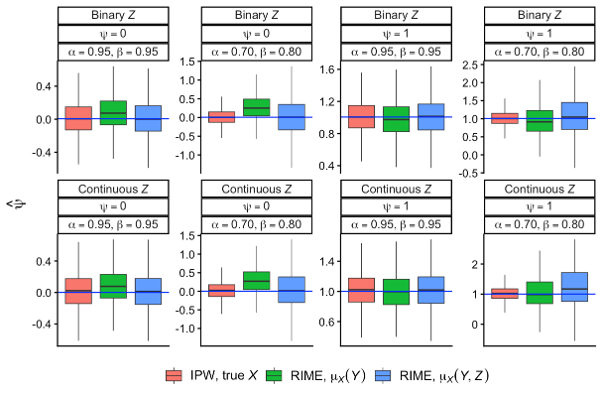} 
	\floatfoot{
		Estimated average treatment effect across 1,000 simulated data sets for the competing estimators. Boxes show the median and interquartile range, whiskers extend to 1.5 times the interquartile range. The blue horizontal line corresponds to the true ATE.
	}
	\label{FigA1}
\end{figure}

\begin{table}[]
	\caption{Bias, Empirical Standard error, and Root Mean Squared Error of 5 estimators of the Average Treatment Effect, by scenario, Distribution of Z, and Amount of Exposure Misclassification for $n=100$}
	\begin{tabular}{lllccc}
		\hline
		&                                &                                               & Bias   & ESE   & RMSE  \\ \cline{4-6} 
		\multicolumn{3}{l}{Scenario 1 ($\psi=0$)}                                               &        &       &       \\
		& \multicolumn{2}{l}{Binary $Z$, $\alpha=\beta=0.95$}                            &        &       &       \\
		&                                & IPW, true $X$                                 & 0.012  & 0.214 & 0.214 \\
		&                                & IPW, $X^*$                                    & 0.008  & 0.209 & 0.209 \\
		&                                & RIME, uncongenial                             & 0.082  & 0.216 & 0.230 \\
		&                                & RIME, congenial                               & 0.009  & 0.239 & 0.239 \\
		& \multicolumn{2}{l}{Binary $Z$, $\alpha=0.70$, $\beta=0.80$}     &        &       &       \\
		&                                & IPW, true $X$                                 & 0.012  & 0.214 & 0.214 \\
		&                                & IPW, $X^*$                                    & -0.004 & 0.207 & 0.207 \\
		&                                & RIME, uncongenial                             & 0.286  & 0.383 & 0.478 \\
		&                                & RIME, congenial                               & 0.033  & 0.582 & 0.583 \\
		& \multicolumn{2}{l}{Continuous $Z$, $\alpha=\beta=0.95$}                        &        &       &       \\
		&                                & IPW, true $X$                                 & 0.017  & 0.232 & 0.232 \\
		&                                & IPW, $X^*$                                    & 0.013  & 0.224 & 0.224 \\
		&                                & RIME, uncongenial                             & 0.083  & 0.226 & 0.241 \\
		&                                & RIME, congenial                               & 0.016  & 0.250 & 0.251 \\
		& \multicolumn{2}{l}{Continuous $Z$, $\alpha=0.70$, $\beta=0.80$} &        &       &       \\
		&                                & IPW, true $X$                                 & 0.017  & 0.232 & 0.232 \\
		&                                & IPW, $X^*$                                    & 0.010  & 0.221 & 0.221 \\
		&                                & RIME, uncongenial                             & 0.315  & 0.428 & 0.531 \\
		&                                & RIME, congenial                               & 0.029  & 0.759 & 0.759 \\
		\multicolumn{3}{l}{Scenario 2 ($\psi=1$)}                                               &        &       &       \\
		& \multicolumn{2}{l}{Binary $Z$, $\alpha=\beta=0.95$}                            &        &       &       \\
		&                                & IPW, true $X$                                 & 0.012  & 0.214 & 0.214 \\
		&                                & IPW, $X^*$                                    & -0.113 & 0.215 & 0.243 \\
		&                                & RIME, uncongenial                             & -0.013 & 0.232 & 0.233 \\
		&                                & RIME, congenial                               & 0.014  & 0.247 & 0.248 \\
		& \multicolumn{2}{l}{Binary $Z$, $\alpha=0.70$, $\beta=0.80$}     &        &       &       \\
		&                                & IPW, true $X$                                 & 0.012  & 0.214 & 0.214 \\
		&                                & IPW, $X^*$                                    & -0.537 & 0.225 & 0.583 \\
		&                                & RIME, uncongenial                             & -0.013 & 0.479 & 0.479 \\
		&                                & RIME, congenial                               & 0.086  & 0.543 & 0.550 \\
		& \multicolumn{2}{l}{Continuous $Z$, $\alpha=\beta=0.95$}                        &        &       &       \\
		&                                & IPW, true $X$                                 & 0.017  & 0.232 & 0.232 \\
		&                                & IPW, $X^*$                                    & -0.108 & 0.234 & 0.257 \\
		&                                & RIME, uncongenial                             & -0.002 & 0.247 & 0.247 \\
		&                                & RIME, congenial                               & 0.021  & 0.255 & 0.256 \\
		& \multicolumn{2}{l}{Continuous $Z$, $\alpha=0.70$, $\beta=0.80$} &        &       &       \\
		&                                & IPW, true $X$                                 & 0.017  & 0.232 & 0.232 \\
		&                                & IPW, $X^*$                                    & -0.524 & 0.236 & 0.575 \\
		&                                & RIME, uncongenial                             & 0.087  & 0.562 & 0.569 \\
		&                                & RIME, congenial                               & 0.197  & 0.759 & 0.784 \\ \hline
	\end{tabular}
	\floatfoot{
		ESE: empirical standard error, RMSE: root mean squared error, IPW: inverse probability weighting, RIME: reparametrized imputation for measurement error. \\
		Bias: the mean of the difference between the estimator and truth, ESE: standard deviation of the point estimates from each estimator, RMSE: square root of the bias squared plus the ESE squared.
	}
\end{table}

\begin{figure}
	\centering
	\caption{Bias for the Estimators by Scenario, Distribution of Z, and Extent of Exposure Misclassification, $n = 10,000$}
	\includegraphics[width=0.70\linewidth]{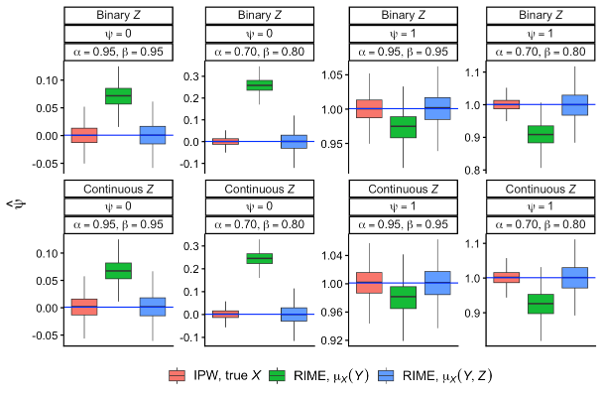} 
	\floatfoot{
		Estimated average treatment effect across 1,000 simulated data sets for the competing estimators. Boxes show the median and interquartile range, whiskers extend to 1.5 times the interquartile range. The blue horizontal line corresponds to the true ATE.
	}
	\label{FigA2}
\end{figure}

\begin{table}[]
	\caption{Bias, Empirical Standard error, and Root Mean Squared Error of 5 estimators of the Average Treatment Effect, by scenario, Distribution of Z, and Amount of Exposure Misclassification for $n=10,000$}
	\begin{tabular}{lllccc}
		\hline
		&                        &                                        & \multicolumn{1}{c}{Bias} & \multicolumn{1}{c}{ESE} & \multicolumn{1}{c}{RMSE} \\ \cline{4-6} 
		\multicolumn{3}{l}{Scenario 1 ($\psi=0$)}                                & \multicolumn{1}{c}{}     & \multicolumn{1}{c}{}    & \multicolumn{1}{c}{}     \\
		& \multicolumn{2}{l}{Binary $Z$, $\alpha=\beta=0.95$}             & \multicolumn{1}{c}{}     & \multicolumn{1}{c}{}    & \multicolumn{1}{c}{}     \\
		&                        & IPW, true $X$                          & 0.001                    & 0.020                   & 0.020                    \\
		&                        & IPW, $X^*$                             & 0.001                    & 0.020                   & 0.020                    \\
		&                        & RIME, uncongenial                      & 0.071                    & 0.021                   & 0.074                    \\
		&                        & RIME, congenial                        & 0.001                    & 0.023                   & 0.023                    \\
		& \multicolumn{2}{l}{Binary $Z$, $\alpha=0.70$, $\beta=0.80$}     &                          &                         &                          \\
		&                        & IPW, true $X$                          & 0.001                    & 0.020                   & 0.020                    \\
		&                        & IPW, $X^*$                             & 0.000                    & 0.020                   & 0.020                    \\
		&                        & RIME, uncongenial                      & 0.259                    & 0.032                   & 0.260                    \\
		&                        & RIME, congenial                        & 0.000                    & 0.043                   & 0.043                    \\
		& \multicolumn{2}{l}{Continuous $Z$, $\alpha=\beta=0.95$}         &                          &                         &                          \\
		&                        & IPW, true $X$                          & 0.001                    & 0.022                   & 0.022                    \\
		&                        & IPW, $X^*$                             & -0.001                   & 0.022                   & 0.022                    \\
		&                        & RIME, uncongenial                      & 0.067                    & 0.022                   & 0.070                    \\
		&                        & RIME, congenial                        & 0.001                    & 0.025                   & 0.025                    \\
		& \multicolumn{2}{l}{Continuous $Z$, $\alpha=0.70$, $\beta=0.80$} &                          &                         &                          \\
		&                        & IPW, true $X$                          & 0.001                    & 0.022                   & 0.022                    \\
		&                        & IPW, $X^*$                             & -0.001                   & 0.020                   & 0.020                    \\
		&                        & RIME, uncongenial                      & 0.245                    & 0.031                   & 0.247                    \\
		&                        & RIME, congenial                        & 0.000                    & 0.043                   & 0.043                    \\
		\multicolumn{3}{l}{Scenario 2 ($\psi=1$)}                                &                          &                         &                          \\
		& \multicolumn{2}{l}{Binary $Z$, $\alpha=\beta=0.95$}             &                          &                         &                          \\
		&                        & IPW, true $X$                          & 0.001                    & 0.020                   & 0.020                    \\
		&                        & IPW, $X^*$                             & -0.119                   & 0.021                   & 0.121                    \\
		&                        & RIME, uncongenial                      & -0.026                   & 0.022                   & 0.034                    \\
		&                        & RIME, congenial                        & 0.001                    & 0.024                   & 0.024                    \\
		& \multicolumn{2}{l}{Binary $Z$, $\alpha=0.70$, $\beta=0.80$}     &                          &                         &                          \\
		&                        & IPW, true $X$                          & 0.001                    & 0.020                   & 0.020                    \\
		&                        & IPW, $X^*$                             & -0.535                   & 0.022                   & 0.535                    \\
		&                        & RIME, uncongenial                      & -0.092                   & 0.038                   & 0.099                    \\
		&                        & RIME, congenial                        & 0.000                    & 0.044                   & 0.044                    \\
		& \multicolumn{2}{l}{Continuous $Z$, $\alpha=\beta=0.95$}         &                          &                         &                          \\
		&                        & IPW, true $X$                          & 0.001                    & 0.022                   & 0.022                    \\
		&                        & IPW, $X^*$                             & -0.123                   & 0.023                   & 0.125                    \\
		&                        & RIME, uncongenial                      & -0.019                   & 0.024                   & 0.031                    \\
		&                        & RIME, congenial                        & 0.001                    & 0.025                   & 0.025                    \\
		& \multicolumn{2}{l}{Continuous $Z$, $\alpha=0.70$, $\beta=0.80$} &                          &                         &                          \\
		&                        & IPW, true $X$                          & 0.001                    & 0.022                   & 0.022                    \\
		&                        & IPW, $X^*$                             & -0.535                   & 0.021                   & 0.535                    \\
		&                        & RIME, uncongenial                      & -0.074                   & 0.041                   & 0.084                    \\
		&                        & RIME, congenial                        & 0.001                    & 0.043                   & 0.043                    \\ \hline
	\end{tabular}
	\floatfoot{
		ESE: empirical standard error, RMSE: root mean squared error, IPW: inverse probability weighting, RIME: reparametrized imputation for measurement error. \\
		Bias: the mean of the difference between the estimator and truth, ESE: standard deviation of the point estimates from each estimator, RMSE: square root of the bias squared plus the ESE squared.
	}	
\end{table}

\end{document}